\documentclass[letterpaper,journal]{IEEEtran}
\IEEEoverridecommandlockouts
\usepackage{cite}
\usepackage{amsmath,amssymb,amsfonts}
\usepackage{algorithm}
\usepackage{algorithmic}
\usepackage{graphicx}
\usepackage{orcidlink}
\usepackage{textgreek}
\usepackage{textcomp}
\usepackage{xcolor}
\usepackage{booktabs}
\usepackage{listings}
\usepackage{url}
\usepackage[T1]{fontenc}  
\usepackage{array}
\usepackage{makecell}
\usepackage[caption=false,font=footnotesize]{subfig}

\def\BibTeX{{\rm B\kern-.05em{\sc i\kern-.025em b}\kern-.08em
    T\kern-.1667em\lower.7ex\hbox{E}\kern-.125emX}}
\lstdefinestyle{cli}{
  basicstyle=\ttfamily\footnotesize,
  breaklines=true,
  breakindent=2em,
  breakatwhitespace=true,
  frame=single,
  backgroundcolor=\color{white},      
  columns=fullflexible,
}

\begin{document}

\title{NetTune: Fine-Tuning Large Language Models for Autonomous Network Configuration}

\author{
    \begin{minipage}{12cm} 
        \centering
        Vishnu Komanduri \orcidlink{0009-0004-7859-4248}, 
        Geovanny Palomino Roldan \orcidlink{0000-0003-0608-4287}, 
        Yao Sun \orcidlink{0000-0001-9282-8734}, \\
        Cong Wang \orcidlink{0000-0002-3319-680X}, 
        Ziqian Dong \orcidlink{0000-0003-3937-1311}, and 
        Roberto Rojas-Cessa \orcidlink{0000-0001-6075-9869}
    \end{minipage}
    \thanks{V. Komanduri, G. Palomino-Roldan, Y. Sun, C. Wang, and R. Rojas-Cessa are with New Jersey Institute of Technology, Newark, NJ 07102. Email: vk379@njit.edu. Z. Dong is with New York Institute of Technology, New York, NY 10023.}
}

\maketitle
\makeatletter
\setlength{\@fptop}{0pt}
\makeatother

\begin{abstract}
The application of large language models (LLMs) to network management requires additional fine-tuning because general-purpose models lack domain-specific knowledge. For this application, LLM-generated network configuration scripts must be error-free to ensure successful execution on real network equipment. However, the stochastic nature of LLMs, combined with the incompleteness of their training data, often leads to inconsistent responses containing invalid or non-executable commands. To improve the correctness of LLMs for network configuration tasks, we propose NetTune, a framework that enhances supervised fine-tuning (SFT) through a high-quality training corpus and an automated prompt-partitioning strategy. NetTune is designed for commercial network hardware and supports configuration categories, including IP addressing, routing, access control lists (ACLs), and virtual local area networks (VLANs). We construct a comprehensive training corpus of network configuration samples and fine-tune the Meta Llama-3.1-8B model. We evaluate NetTune under SFT and the proposed strategies using a strict pass/fail evaluation methodology based in the GNS3 network emulation environment, and Bayesian classification and conformal prediction to estimate configuration correctness of NetTune responses. Experimental results show that NetTune achieves configuration correctness of 95\% and outperforms popular general-purpose LLMs. Furthermore, we demonstrate that the proposed framework can be effectively applied to other small LLMs.

\end{abstract}

\section{Introduction}

The rapid proliferation of large language models (LLMs) has enabled significant advancements across various domains. LLMs are widely used for numerous tasks, including content generation, summarization, data analysis, writing, and coding, to improve productivity and efficiency \cite{annepaka2025large}. Although general-purpose LLMs, such as OpenAI's ChatGPT \cite{openai2024gpt4technicalreport} and Google's Gemini \cite{geminiteam2025geminifamilyhighlycapable}, are primarily used for general tasks, industries have become increasingly reliant on these models to support a wide variety of domain-specific applications \cite{10.1145/3706599.3719677}. However, the probabilistic nature of these models, the limited transparency of their training data, concerns about privacy guarantees, and the lack of domain-specific training can pose challenges to their use in specialized applications \cite{bang-etal-2025-hallulens}. Additionally, the probabilistic operation of general-purpose LLMs can result in inconsistent and uncertain outputs, including hallucinations, making reliability a major challenge for their adoption in network design and configuration \cite{bang-etal-2025-hallulens}.


Integrating LLMs into network planning and configuration presents significant challenges due to the inherent complexity of networks and the dependencies among network devices \cite{ROLLS2005447}. Unlike writing and composition tasks, network configuration requires compliance with objective rules defined by the commands supported by network equipment, as well as by network connectivity and operational requirements. LLMs are well suited for identifying network intents and translating them into configurations for network automation, thereby supporting the realization of intent-based networking. However, accurately interpreting network intents and translating them into machine-readable commands that execute correctly on network devices requires additional mechanisms and validation \cite{https://doi.org/10.1002/nem.70029}.

For instance, general-purpose LLMs are primarily trained on human-written text, which may contain conflicting opinions, subjective information, and erroneous content \cite{du2024survey}. Consequently, these models may lack sufficient knowledge to capture network dynamics or determine how individual configuration changes propagate across large network topologies. This limited knowledge of networking equipment operating systems, network topologies, and protocols can lead to interpretation errors, syntactic errors, and incomplete responses, hindering the adoption of LLMs for network automation.


An approach for specializing general-purpose LLMs for domain-specific tasks is supervised fine-tuning (SFT) \cite{pareja2024unveilingsecretrecipeguide}, which adapts pretrained LLMs to specific domains using domain-specific training data. SFT has gained popularity across several fields, including circuit design, legal interpretation \cite{yue2023disc}, and computer applications. However, achieving high performance in network design and configuration remains challenging, as a single error can prevent the successful execution of a generated configuration on actual network hardware. Moreover, despite the growing adoption of SFT, it remains unclear which characteristics of the training dataset most effectively improve learning efficiency and inference performance.


We address these challenges by answering the following research question: Can a training strategy be used to fine-tune an LLM to achieve high accuracy for practical applications in automated network management? Considering the limitations of training data, we further investigate the following question: To what extent is the performance of an LLM determined by the dataset used for fine-tuning and the prompting strategy used during inference?
To address these questions, we propose NetTune, a SFT framework for LLMs that reliably generates network configuration commands to facilitate network and device configuration automation. Our contributions are threefold. First, we propose the NetTune framework, which combines (a) SFT using network configuration commands for commercial routers, (b) sample tagging in the training dataset to improve the identification of relevant information during fine-tuning, and (c) prompt partitioning during inference to improve the performance of an LLM for network configuration tasks. Second, we address the model reliability gap by evaluating NetTune using Bayesian classification and conformal prediction to estimate the confidence associated with each LLM response. Third, we construct a custom database of carefully curated network configuration prompts consisting of 3,000 training samples, 600 verification samples, and 1,000 testing prompts. These strategies result in a model with improved awareness of network topology and high correctness in the generation of configuration scripts.

We test the generated scripts in the GNS3 network simulator \cite{7044343}, which emulates network devices and their configurations. These tests determine whether each generated configuration passes or fails for prompts evaluated under SFT, SFT with sample tagging (tagging), prompt partitioning, and a combination of these strategies, allowing us to assess the impact of each proposed improvement. The resulting responses are analyzed using Bayesian classification to estimate the accuracy of the experimental results and conformal prediction to estimate the likelihood that an LLM response will pass or fail the evaluation. 

Our results show that NetTune achieves over 95\% accuracy, approximately 20\% higher than that achieved by state-of-the-art general-purpose LLMs, including OpenAI's ChatGPT and Google's Gemini. Moreover, we demonstrate that NetTune can improve the performance of other base LLMs, including StarCoder2-7B \cite{li2023starcodersourceyou} and Mistral-7B-v0.1 \cite{jiang2023mistral7b}.

The remainder of this paper is organized as follows: Section \ref{sec:RelatedWorks} discusses related work, Section \ref{sec:NetTune} introduces the proposed NetTune framework, Section \ref{sec:evaluation} presents the experiments and results, and Section \ref{sec:conclusions} presents our conclusions. 
 
\section{Related Work}
\label{sec:RelatedWorks}

\begin{table*}[!t]
\centering
\caption{Comparison of LLM Frameworks across Network Management and Configuration.}
\label{tab:LLMs-in-net-config}
\footnotesize
\setlength{\tabcolsep}{7.0pt}
\begin{tabular}{lccccccc} 
\toprule
\textbf{Model} & \textbf{Approach} & \textbf{Scope} & \textbf{Public} & \textbf{Network}  &\textbf{Tested on} & \textbf{Performance} & \textbf{Test} \\
 &  &  & \textbf{Dataset} & \textbf{Function Coverage}  &\textbf{device} &\textbf{metric} & \textbf{principle}\\
\midrule
NetLLM\cite{10.1145/3651890.3672268} & DD-LRNA & Mgmt & $\checkmark$ & VP, ABR, CJS & $-$ & QoE, MAE  & Bit rate, CNN \\ 

TrafficGPT \cite{10.1145/3674213.3674217} & Pre-training &  Mgmt & $-$ & Flow generation &$-$ & F1 score  & Classification \\ 

ConfigReco \cite{10327705} & Graph theory & Conf & $-$ & Routing & $-$ & Coverage & String matching \\ 

Komanduri's \cite{KomanduriICAIIC25} & Net. Diag. &  Conf & $-$ & IP, Routing & $-$ & Accuracy (discrete) & Pointage, rules \\ 

GeNet \cite{ifland2025genetmultimodalllmbasedcopilot} & Net. Diag. &  Conf & $\checkmark$ & IP, ACL & $-$ & Accuracy (discrete)& GPT4o, rules \\ 

PreConfig \cite{11381598} & SFT &  Conf/Transl & $-$ & Routing, ACL & $-$ & ConfigBLEU  & String matching \\  

NetTune (Proposed) & SFT, Tagging, & Conf & $\checkmark$ & IP, Routing, ACL, & $\checkmark$  & Accuracy (binary) &  Automated\\ 
 & Partitioning & &  &  VLAN &   &   & GNS3  \\
\midrule
\end{tabular}
\end{table*}


The application of LLMs to networking has been explored to automate tasks such as network management, configuration, and modeling, thereby assisting engineers in managing and optimizing network performance \cite{10.1145/3651890.3672268,10.1145/3674213.3674217,10327705,KomanduriICAIIC25,ifland2025genetmultimodalllmbasedcopilot,11381598}. NetLLM \cite{10.1145/3651890.3672268} applied LLMs to networking problems using data-driven low-rank network adaptation (DD-LRNA) to acquire domain-specific knowledge. It also leveraged multimodal encoders to combine data from different formats and improve the efficiency of response generation. NetLLM was evaluated on viewport prediction (VP), cluster job scheduling (CJS), and adaptive bitrate streaming (ABR) tasks. For ABR, it achieved an average quality of experience (QoE) of 99\% in simulation environments, where QoE was derived from the mean absolute error (MAE). TrafficGPT \cite{10.1145/3674213.3674217} used a pretrained Transformer architecture to address real-time traffic analysis problems and achieved an average Macro-F1 score of 0.5 on established datasets for network packet-header generation.


The network automation methodology ConfigReco \cite{10327705} employs graph theory to generate more reliable LLM responses. To assess the effectiveness of the model across broader network configuration scenarios, ConfigReco uses a coverage metric and achieves a coverage score of 93\% on a graph-compliant testing database. Komanduri et al. \cite{KomanduriICAIIC25} and GeNet \cite{ifland2025genetmultimodalllmbasedcopilot} use network topology diagrams to generate more reliable network configurations. Komanduri et al. evaluate the generated responses using a scoring system that deducts points for each faulty entry and report an accuracy of approximately 90\%. GeNet evaluates the generated responses by comparing them with the corresponding solutions for 250 questions using GPT4o and achieves an accuracy of 79\% for network implementation scenarios with predefined solutions.


PreConfig \cite{11381598} employed SFT for networking applications and developed a system for evaluating tasks such as configuration-command translation, completion, and generation. Its performance was evaluated using ConfigBLEU, a metric that combines the traditional $n$-gram matching of BLEU with syntactic tree analysis to measure the similarity between generated responses and reference configurations. PreConfig achieved a ConfigBLEU score of 77 for network configuration tasks when evaluated on a specialized testing dataset.
Prompt-engineering techniques have also been used to define and simplify problem statements to improve the accuracy of LLM responses \cite{chen2025unleashing}. Such techniques can be effective for general-purpose LLMs trained across a wide variety of domains, but these models may struggle to identify the appropriate domain and apply the relevant knowledge based solely on the user's query.


As observed above, each configuration study addresses a different networking task using distinct evaluation schemes and performance metrics, making direct comparisons among existing approaches challenging. Although advances in generative AI have substantially improved the performance of LLMs in networking applications, these models still face challenges in achieving the high level of correctness required for generating commands that can successfully configure network equipment. Furthermore, existing evaluation methods do not directly assess whether generated commands would execute successfully on network devices using a strict pass/fail criterion.

The proposed NetTune framework addresses this gap through SFT using a training database that explicitly covers a variety of network configuration functions, tagging to improve configuration accuracy, and a strict evaluation methodology that determines whether an LLM-generated configuration can be executed successfully without user intervention. Table \ref{tab:LLMs-in-net-config} compares existing LLM-based frameworks according to their approaches, target network management or configuration tasks, availability of training datasets, coverage of network functions in the training data, testing of LLM-generated commands on network devices, reported performance, and evaluation methodologies. As shown in the table, although some existing approaches use publicly available training datasets, their evaluation methodologies differ substantially. Most network configuration approaches rely on indirect evaluation methods that may not accurately represent the outcome of executing an LLM-generated configuration on an actual network device. NetTune instead uses a network simulation and emulation environment that provides device responses representative of those produced by actual routers and switches.

\section{Proposed NetTune Framework}
\label{sec:NetTune}

\begin{figure*}[htb!]
    \centering
    \includegraphics[width=0.9\textwidth]{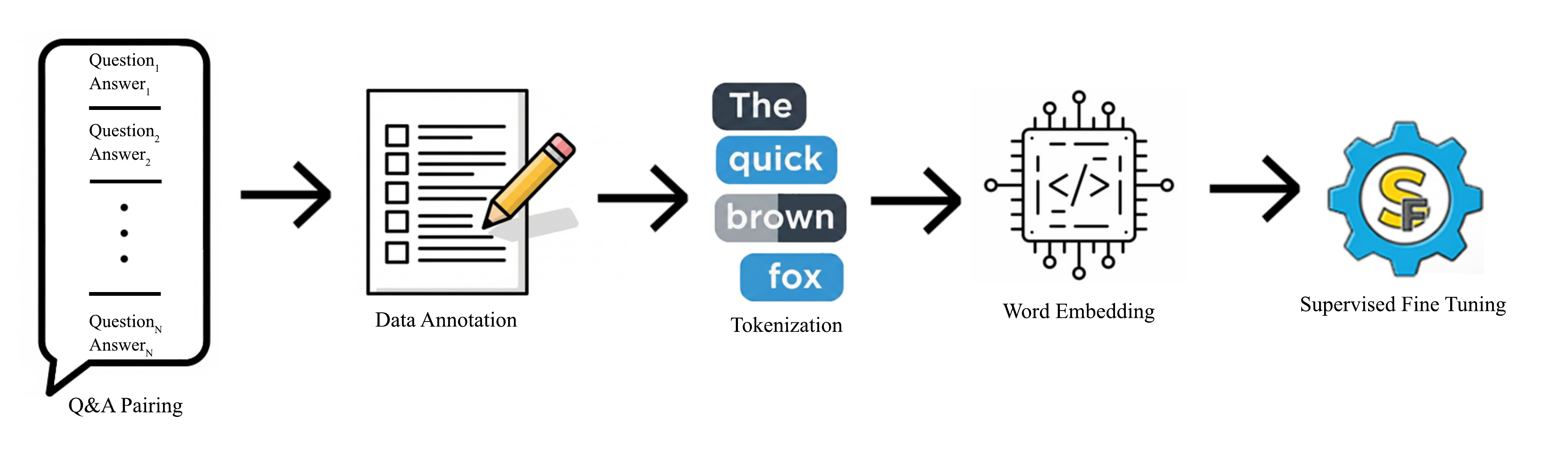}
    \caption{Workflow of data pre-processing for LLM training.}
    \label{fig:Preprocessing}
\end{figure*}

The primary goal of NetTune is to take a network configuration prompt as input and generate command-line interface (CLI) configuration commands that can be executed successfully on network devices. This approach aims to assist network operators and facilitate network automation. Given the wide variety of available LLMs and the limited ability to modify their internal architectures, NetTune treats the base LLM as a black-box system. We select a base LLM with a relatively small number of parameters because we expect the effects of fine-tuning to be more readily observable and measurable in such models. Therefore, we adopt Meta Llama-3.1-8B as the base model for NetTune \cite{wolf2020huggingfacestransformersstateoftheartnatural}. Other base models, including StarCoder and Mistral, are also evaluated, as described in Section \ref{sec:evaluation}.


\subsection{Configuration Categories}
The primary goal for the base LLM is to learn the composition of network configuration commands, including their syntax, sequence, and spelling, so that they can be executed error-free by networking hardware in response to a user-provided prompt.
Because Cisco network equipment is widely deployed in industry, we target Cisco network devices and their operating system in our evaluation. This research is not sponsored, funded, or otherwise supported by Cisco Systems, Inc.

The CLI commands considered in this paper are classified into the following four categories:
\paragraph{IP Prompts}

The IP category consists primarily of basic network configuration tasks, such as assigning IP addresses to router interfaces, setting hostnames, configuring passwords, and enabling Message of the Day (MOTD) messages. These prompts are commonly used and are generally simple and straightforward. The category includes MOTD, IP configuration, password configuration, and combinations of password and MOTD prompts.

\paragraph{Routing Prompts} 
Routing prompts can be divided into several subcategories, with each requiring distinct syntax depending on the routing protocol involved. Examples include Open Shortest Path First version 2 (OSPFv2), Routing Information Protocol (RIP), Enhanced Interior Gateway Routing Protocol (EIGRP), and IP routing. Furthermore, routing is a complex and interdependent task because it requires the configuration and communication of multiple network devices.

\paragraph{VLAN Prompts} Virtual Local Area Network (VLAN) prompts can typically be divided into two subcategories. The first targets switches and focuses on VLAN provisioning, while the second targets routers and configures VLANs using the traditional router-on-a-stick (RoS) model, which enables traffic to flow between multiple VLANs through a dedicated router.

\paragraph{ACL Prompts} 
Access Control List (ACL) prompts have a wide variety of applications, and network devices can typically include a large number of ACL rules to permit, deny, or otherwise control individual flows or ranges of flows through a network link or node. Flows are defined by combinations of IP addresses, protocols, and transport-layer ports. Furthermore, the Cisco CLI supports both standard and extended ACLs, as well as numbered and named ACLs, adding further variation to the configuration syntax. This diversity makes ACL prompts more challenging to implement correctly than prompts in the other categories.

\subsection{NetTune}

\begin{figure}[!t]
    \centering
    \includegraphics[width=0.39\textwidth]{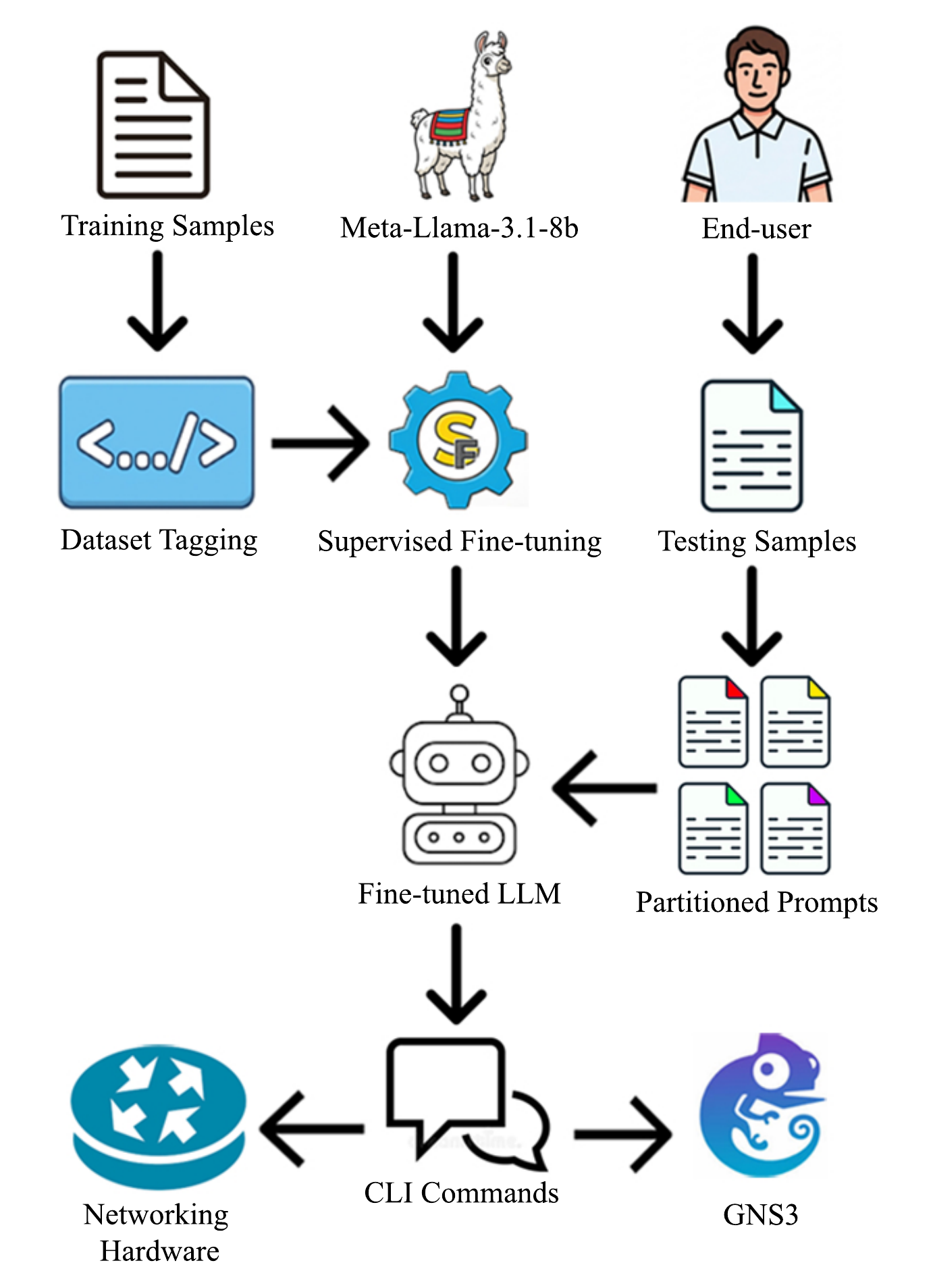}
    \caption{System design of NetTune.}
    \label{fig:blockDiagram}
\end{figure}

The framework consists of the adoption of a model that is fine-tuned to handle the network configuration of actual hardware, a corpus of training and verification data, and two optimization strategies to improve learning and inference: tagging and prompt partitioning. The NetTune framework is presented in Figure \ref{fig:blockDiagram}, and the components are described below.

\paragraph{Model and Fine Tuning}
The Meta Llama-3.1-8b base model is fine tuned with our training database, using low rank adaptation (LoRA) \cite{hu2021loralowrankadaptationlarge}, for three epochs, to create a Parameter Efficient Fine-tuning (PEFT) model that is ready for end-user inference.  By leveraging LoRA, we freeze the original weights of the base model and inject smaller adaptation layers into the Query, Key, Value and Projection matrices of the transformer to perform parameter-efficient fine-tuning, and produce a novel fine-tuned model that combines the existing capabilities of the base-model with new features learned from the training dataset.   

\paragraph{Training Samples}
We develop a training database and a verification database with samples of networks with various levels of complexity, number of devices, links, and configuration tasks. The correctness of the samples is verified by inspection and evaluated through its execution in GNS3 \cite{7044343}. The testing on GNS3 is automated and verifies that a correct sample is fully compatible with the hardware operating system. The test performed with GNS3 establishes a binary pass/fail score for each LLM response, as it occurs on actual networking hardware. This test verifies and corrects the training data, in terms of typos and syntax, and the sequence of the commands. Tests on actual hardware have been performed to verify the compatibility of GNS3. 3,000 training samples are divided equally into the four groups of 750 samples each and the 600 verification samples into groups of 150 samples per category. Our database will be made publicly available at \cite{LLMFineTuningdatabase}.

\paragraph{Optimization with Tagging}
In the considered network equipment, there are two formats of ACL configuration commands: Standard and Extended. Unlike alternative categories such as IP, Routing or VLAN, both the Standard and Extended ACL prompts use very similar syntax, as shown in Figures \ref{fig:aclStandard} and \ref{fig:aclExtended}, before tagging.  

Although the syntax of an ACL configuration initially starts off the same, depending on the chosen ACL rule, the next few strings are drastically different, which leads the LLM to hallucinate between the standard and extended ACL syntax. Other categories, such as Routing, do not suffer from this problem, as the routing syntax is unique per protocol.

\newsavebox{\boxStandard}
\newsavebox{\boxExtended}
\begin{lrbox}{\boxStandard}
  \begin{minipage}{0.93\columnwidth} 
    \begin{lstlisting}[style=cli]
access-list <1-99 | 1300-1999> 
{permit | deny | remark} <source-ip> 
[wildcard-mask] [log]
    \end{lstlisting}
  \end{minipage}
\end{lrbox}
\begin{lrbox}{\boxExtended}
  \begin{minipage}{0.93\columnwidth}
    \begin{lstlisting}[style=cli]
access-list <100-199 | 2000-2699> 
{permit | deny | remark} <protocol> <source-ip> 
[wildcard] [operator port] <dest-ip> 
[wildcard] [operator port] [established] [log]
    \end{lstlisting}
  \end{minipage}
\end{lrbox}
\begin{figure}[!t] 
  \centering
  \subfloat[Standard ACLs]{\label{fig:aclStandard}{\usebox{\boxStandard}}}
  \vspace{0.1em} 
  \subfloat[Extended ACLs]{\label{fig:aclExtended}{\usebox{\boxExtended}}}
  \caption{Cisco CLI syntax for ACL rules.}
  \label{fig:overall_acl}
\end{figure}

To overcome this problem, we propose an approach that involves preprocessing the training data during tokenization by adding domain-specific artifacts to the training database to improve the model's learning capability and clarity. We refer to this process as tagging.
Figure \ref{fig:tagged_acl} shows an example of tagging the training dataset for ACL samples. 
A sample is modified by pre-pending external tags such as \textit{ACL\_TYPE=EXTENDED}, as shown in the figure. 
To accommodate the introduction of structural tagging, we implement a padding mask during the fine-tuning process to ensure that the cross-entropy loss function of fine-tuning focuses exclusively on the structural and semantic context of network configuration and ignores the variations of padding which stem from greater token length.
As tagging is a data pre-processing methodology, the SFT and LoRA parameters, along with the base-model and the amount of training, are all kept the same. Furthermore, only the ACL categories are tagged, while the others are left intact.

\newsavebox{\boxOriginal}
\newsavebox{\boxTagged}
\begin{lrbox}{\boxOriginal}
  \begin{minipage}{0.93\columnwidth} 
    \begin{lstlisting}[style=cli]
enable 
configure terminal 
hostname R10 
interface GigaBitEthernet0/0/0 
ip address 10.0.0.1 255.255.255.0 
no shutdown 
interface GigaBitEthernet0/0/1 
ip address 172.16.10.1 255.255.255.252 
no shutdown 
exit 
access-list 101 deny tcp any any eq telnet 
access-list 101 permit ip any any 
interface GigaBitEthernet0/0/0 
ip access-group 101 in 
exit 
end 
    \end{lstlisting}
  \end{minipage}
\end{lrbox}
\begin{lrbox}{\boxTagged}
  \begin{minipage}{0.93\columnwidth}
    \begin{lstlisting}[style=cli]{tabsize=2,keepspaces=true}
enable 
configure terminal 
hostname R10 
interface GigaBitEthernet0/0/0 
ip address 10.0.0.1 255.255.255.0 
no shutdown 
interface GigaBitEthernet0/0/1 
ip address 172.16.10.1 255.255.255.252 
no shutdown 
exit 
[ACL_TYPE=EXTENDED] access-list 101 deny tcp any any eq telnet 
[ACL_TYPE=EXTENDED] access-list 101 permit ip any any 
interface GigaBitEthernet0/0/0 
ip access-group 101 in 
exit 
end
    \end{lstlisting}
  \end{minipage}
\end{lrbox}

\begin{figure}[!t] 
  \centering
  \subfloat[ACL syntax prior to tagging\label{fig:beforeTagging}]{\usebox{\boxOriginal}}
  \vspace{0.1em} 
  \subfloat[ACL syntax with tagging\label{fig:afterTagging}]{\usebox{\boxTagged}}
  \caption{CLI syntax for ACL rules and an example of tagging.}
  \label{fig:tagged_acl}
\end{figure}

\paragraph{Optimization with Prompt Partitioning}

As tagging is a data pre-processing approach, it primarily addresses the dataset's quality prior to LLM SFT. However, as shown in Figure \ref{fig:Preprocessing}, there are multiple stages in the fine-tuning pipeline, all of which are equally important to the overall performance of the system. We theorize that to effectively improve the quality of LLM responses, we must address multiple stages of the pipeline to ensure full refinement of the generated outputs. 

Prompt partitioning reduces the complexity of an existing input prompt by dividing it into multiple sub-prompts to improve the understanding capabilities of an LLM \cite{komanduri2025partitioning}. Each partitioned prompt aims to simplify the request made to the LLM. As an inference methodology, partitioning reduces the sequence length that the model sees, thereby increasing the effective relevance of the remaining context and narrowing the relevant candidates of key/value pairs over which the attention mechanism forms its probability distribution.
This methodology can be applied to any LLM as it guides the model in simpler directions without necessarily modifying its internal design or pre-training processes.
We argue that prompt partitioning may increase the effectiveness of LLM responses for network configuration tasks because of the numerous network elements with different task deliverables. Therefore, we propose a partitioning methodology, as described in Algorithm \ref{alg:partitioning}, to successfully partition the prompts into the four categories. 
The partitioning process is described as follows:

Let $P$ be an input prompt represented as a string over an alphabet $\Sigma$. We define a segmentation function that decomposes the prompt into an ordered sequence of sentences $\mathrm{Seg}(P) = (s_1, \dots, s_n)$ such that:
\begin{equation}
P = s_1 \Vert s_2 \Vert \cdots \Vert s_n
\end{equation}
where $\Vert$ denotes sentence concatenation induced by segmentation.

We define a dictionary $D$ keyed by network element identifiers such as IDs, hostnames, IP addresses, etc. where each value maps to associated metadata, such as \textit{extras} and \textit{ACL}:
\begin{equation}
D: \mathcal{K}_D \rightarrow \mathcal{V}
\end{equation}

To account for sentences lacking specific network identifiers, we define an extended key space $\mathcal{K}$ where \textit{general} consists of all non-specific text:
\begin{equation}
\mathcal{K} = \mathcal{K}_D \cup \{\textit{general}\}
\end{equation}

We then define a key extraction function $\kappa$ that can identify the network IDs referenced by a sentence $s_i$:
\begin{equation}
\kappa(s_i) = \{ k \in \mathcal{K}_D \mid s_i \text{ contains identifier } k \} \subseteq \mathcal{P}(\mathcal{K})
\end{equation}
The assignment function $A(s_i)$ then maps each sentence to its corresponding keys:
\begin{equation}
A(s_i) =
\begin{cases}
\kappa(s_i), & \kappa(s_i) \neq \emptyset \\
\{\textit{general}\}, & \kappa(s_i) = \emptyset
\end{cases}
\end{equation}

For a key $k \in \mathcal{K}$, we define the indexed sentence set $I_k$ as the set of indices of all sentences belonging to that key, and the corresponding grouped output $O_k(P)$ as:
\begin{equation}
I_k = \{ i \mid k \in A(s_i) \}, \quad O_k(P) = (s_i)_{i \in I_k}
\end{equation}

We also define the partitioned output $\Pi(P)$ as the set of all grouped outputs:
\begin{equation}
\Pi(P) = \{ O_k(P) \mid k \in \mathcal{K} \}
\end{equation}

\begin{algorithm}
\footnotesize
\caption{Network partitioning algorithm}
\label{alg:partitioning}
\begin{algorithmic}[1]
\REQUIRE prompt $P$
\STATE $P \gets \textsc{Preprocess}(P)$ \COMMENT{Remove whitespace, ordinal words}
\STATE $D \gets \{\text{general}: \{\text{extras}=[\,],\ \text{acl}=[\,]\}\}$
\STATE $h \gets \textsc{null}$
\STATE $D \gets D \cup \textsc{ExtractDevices}(P)$

\FOR{each $s \in \textsc{Split}(P, \text{``.''})$}
    \STATE $s \gets \textsc{Strip}(s)$
    \IF{$s = \emptyset$}
        \STATE \textbf{continue}
    \ENDIF

    \STATE $type \gets \textsc{ClassifySentence}(s)$
    \STATE \textbf{switch} $type$ \textbf{do}
    \STATE \hspace{1em} \textbf{case} \texttt{HOSTNAME}:
        \STATE \hspace{2em} $h \gets \textsc{ExtractHostname}(s)$
        \STATE \hspace{2em} $D[h] \gets D[h] \cup \{\text{extras}=[s]\}$
    \STATE \hspace{1em} \textbf{case} $\texttt{INTERFACE}$  $\lor$  $\texttt{ROUTING}$:
        \STATE \hspace{2em} \textbf{if} $h \neq \textsc{null}$ \textbf{then}
            \STATE \hspace{3em} append $s$ to $D[h].extras$
        \STATE \hspace{2em} \textbf{end if}
    \STATE \hspace{1em} \textbf{case} \texttt{ACL}:
        \STATE \hspace{2em} append $s$ to $D[\textsc{FindMatchingDevice}(s, D)].acl$
    \STATE \hspace{1em} \textbf{default}:
        \STATE \hspace{2em} $target \gets \textsc{FindMatchingDevice}(s, D)$
        \STATE\hspace{2em} append $s$ to $D[target].extras$
    \STATE \textbf{end switch}
\ENDFOR

\STATE $O \gets [\,]$
\FOR{each $(id, info) \in D$}
    \IF{$\textsc{HasContent}(info.extras) \lor \textsc{HasContent}(info.acl)$}
        \STATE append $\textsc{BuildStatement}(id, info)$ to $O$
    \ENDIF
\ENDFOR

\STATE \textbf{return} $(O = [\,]) \, ? \, [P] : O$
\end{algorithmic}
\end{algorithm}

Figure \ref{fig:beforePartition} shows an example original prompt, which is partitioned into two prompts as shown in Figure \ref{fig:afterPartition}, after applying the partitioning algorithm. The partition algorithm aims at creating one prompt per network equipment, while concatenating contextual information from neighboring network elements as necessary. 
\newsavebox{\boxPrePartitioned}
\newsavebox{\boxPartitioned}
\begin{lrbox}{\boxPrePartitioned}
  \begin{minipage}{0.93\columnwidth} 
    \begin{lstlisting}[style=cli]
Provide Cisco CLI commands to setup two VLAN's 
on a Cisco Switch. VLAN 5 is named DMZ and is 
configured with an IP address of 172.30.1.1 and
a subnet mask of 255.255.255.0. VLAN 15 is named 
Servers and is configured with an IP address of 
172.30.2.1 and a subnet mask of 255.255.0.0. 
    \end{lstlisting}
  \end{minipage}
\end{lrbox}
\begin{lrbox}{\boxPartitioned}
  \begin{minipage}{0.93\columnwidth}
    \begin{lstlisting}[style=cli]
Provide Cisco CLI Commands to setup VLAN 5 on 
a switch. VLAN 5 is named DMZ and is 
configured with an IP address of 172.30.1.1 
and a subnet mask of 255.255.255.0.

Provide Cisco CLI Commands to setup VLAN 15 on 
a switch. VLAN 15 is named Servers and is 
configured with an IP address of 172.30.2.1 
and a subnet mask of 255.255.0.0.\end{lstlisting}\end{minipage}
\end{lrbox}
\begin{figure}[!t] 
  \centering
  \subfloat[Original prompt\label{fig:beforePartition}]{\usebox{\boxPrePartitioned}}
  \vspace{0.1em} 
  \subfloat[Partitioned prompts\label{fig:afterPartition}]{\usebox{\boxPartitioned}}
  \caption{Example of prompt partitioning.}
  \label{fig:partitioned_acl}
\end{figure}

\paragraph{Sample Testing}
Sample testing is performed using the training database to evaluate NetTune's responses. Simulation software such as GNS3, enables automated configuration script testing in a network emulator. We use a validation dataset, with 150 prompts per category (IP, Routing, VLAN and ACL) to identify loss and assess convergence. The testing dataset contains 250 prompts per category and is verified in the same way as the training dataset, with a pass or fail outcome. 

\subsection{Evaluation of NetTune with Analytical Methods}
\label{sec:theory}
As mentioned above, we can model NetTune as a black box and estimate its performance using two distinct methods: Bayesian Beta Binomial \cite{longjohn2025bayesian} and Conformal Prediction \cite{ye2024benchmarking}. In the Bayesian classification, we model the future-proof accuracy $\theta_c$ across infinite unseen prompts. In the second method, we utilize a {\it conformal predictor} to measure the expected performance of the model's  response through a pass/fail prediction mechanism using a quantile threshold value $q_\alpha$. For brevity, Table \ref{tab:bayesianVariables} describes the variables used in the following discussion.

\begin{table}[!t]
\caption{Variables of the theoretical formulation.}
\label{tab:bayesianVariables}
\centering
\renewcommand{\arraystretch}{1.1}
\begin{tabular}{ll}
\toprule
\textbf{Variable} & \textbf{Description} \\ \midrule
$\pi$          & Stochastic black-box model\\
$\textit{I}$  & Input sequence \\   
$O$            & Greedy-decoded output sequence $(t_1, \dots, t_T)$ \\
$c$            & Categorical index \\
$\mathcal{C}$  & Set of categories $\{\mathrm{IP}, \mathrm{ACL}, \mathrm{Routing}, \mathrm{VLAN}\}$ \\
$m$            & Index of question/answer pairs ($1, \ldots, M_c$) \\
$M_c$          & Total number of prompts for category $c$ \\
$X_{c,m}$      & Pass/fail indicator for prompt $m$ in category $c$ \\
$K_c$          & Total successful passes in category $c$ \\ 
$\textit{k}$   & Observed successes \\
$\theta_c$     & Latent true accuracy \\
$\alpha_0, \beta_0$ & Initial uniform prior of the Beta distribution \\ 
$I$            & Input sequence \\
$t_j$          & Token at position $j$ \\
$\mathcal{V}$  & Vocabulary of all tokens \\
$p_j(I,O)$    & Softmax probability assigned to token $t_j$ \\ 
$s_{\mathrm{MIN}}(I,O)$ & Minimum softmax token probability score \\
$\alpha(I,O)$ & Nonconformity score \\
$\{(I_i,O_i)\}_{i=1}^n$ & Calibration set of data \\
$\alpha_i$     & Nonconformity score for $i$-th calibration sample \\
$n$            & Number of samples in the calibration set \\ 
$\varepsilon$    & Target error level \\
$q_\alpha$     & Conformal threshold \\
$C(I)$         & Prediction set of acceptability \\ 
\bottomrule
\end{tabular}
\end{table}

\subsubsection{Bayesian Classification}
The Bayesian Beta Binomial framework is used to identify the underlying distribution of the NetTune's response mechanism, and infer the latent competence of the model, with respect to various categories. 

We evaluate NetTune as a stochastic black-box, $\pi$, which induces a conditional probability
${P}\!\left(O_m^{c}\mid I_m^{c}\right)$ over outputs $O$ and inputs $I$ across category \textit{c} for \textit{m} questions/answers pairs. 
The categories are defined as
$c \in \mathcal{C}$, where $ \mathcal{C} = \{\mathrm{IP}, \mathrm{ACL}, \mathrm{Routing}, \mathrm{VLAN}\}$ 
and $m = \{1, \ldots, M_c$\} denotes the index of the question/answer pairs. 
We define a pass/fail indicator $X$ for category \textit{c} and prompt \textit{m}, 
$X_{c,m} \in \{0,1\}$, where:
\begin{equation}
X_{c,m} = 
\begin{cases} 
1, & \text{if output is syntactically correct} \\
0, & \text{otherwise}
\end{cases}
\end{equation}

Let \textit{$K_c$} denote the number of successful passes out of \textit{$M_c$} responses for a given category \textit{c}. Assume that \textit{$K_c$} follows a binomial distribution parameterized by the latent success probability $\theta_c$. 

\begin{equation}
K_c = \sum_{m=1}^{M_c} X_{c,m}
\end{equation}

\begin{equation}
K_c \sim \text{Binomial}(M_c, \theta_c)
\end{equation}

We model $\theta_c$ 
using the Bayesian Beta-Binomial framework 
with an initial uninformative uniform prior $\theta_c \sim \mathrm{Beta}(\alpha_0, \beta_0)$. 
The probability density function (PDF) is given by \cite{gelman1995bayesian}:
\begin{equation}
p(\theta_c \mid \alpha_0, \beta_0) = \frac{\theta_c^{\alpha_0 - 1}(1-\theta_c)^{\beta_0 - 1}}{B(\alpha_0, \beta_0)}, \quad \theta_c \in [0,1]
\end{equation}
where $B(\alpha_0, \beta_0) = \frac{\Gamma(\alpha_0)\Gamma(\beta_0)}{\Gamma(\alpha_0 + \beta_0)}$
is the Beta function and $\Gamma(\cdot)$ denotes the Gamma function. The observed counts $K_c$ given $\theta_c$ is modeled as a Binomial with Probability Mass Function (PMF) \cite{gelman1995bayesian}:
\begin{gather}
p(K_c = k \mid \theta_c, M_c) = \binom{M_c}{k} \theta_c^{k}(1-\theta_c)^{M_c - k}, \notag\\
k \in \{0, 1, \ldots, M_c\}
\end{gather}

Let us assume that for $M_c$ prompts of category \textit{c}, there exist \textit{k} passes and {$M_c-k$} failures. As the beta distribution is a conjugate to the binomial likelihood, the posterior distribution of NetTune's true accuracy can be formulated as follows \cite{gelman1995bayesian}: 
\begin{equation}
\theta_c \mid K_c = k \sim \mathrm{Beta}(\alpha_0 + k, \beta_0 + M_c - k)
\end{equation}
\begin{equation}
\mathbb{E}[\theta_c \mid K_c] = \frac{\alpha_0 + k}{\alpha_0 + \beta_0 + M_c}
\end{equation}

We further define the Bayesian accuracy (\textit{BP}) as:

\begin{equation}
\textit{BP}=\left(\mathbb{E}[\theta_c \mid K_c]\times 100\right)\%
\end{equation}

\subsubsection{Conformal Prediction}
Next, we model a NetTune output using a conformal prediction mechanism to produce a theory-backed risk assessment and to design a methodology to identify responses that are syntactically correct without manual evaluation.

We apply the model's token-level logit probabilities from a generated response to compute the risk of failure as follows: 
For an input \(I\), we consider the greedy-decoded output \(O=(t_1,\dots,t_T)\) constructed such that each token $t_j$ is the most probable, given the preceding context:
\begin{equation}
t_j = \arg\max_{t \in \mathcal{V}} P(t \mid I, t_1, \dots, t_{j-1})
\end{equation}

For each token position \(j\in\{1,\dots,T\}\), let \(p_j(I,O)\in(0,1)\) be the model's softmax probability assigned to the produced token \(t_j\).
We define the minimum softmax token probability score as our conformal heuristic, to identify the probability of the weakest token the model generates to identify the weakest-link of a set of commands: 
\begin{equation}
s_{\mathrm{MIN}}(I,O) = \min_{1 \le j \le T} p_j(I,O)
\end{equation}

We then convert this heuristic into a nonconformity score:
\begin{equation}
\alpha(I,O) = 1 - s_{\mathrm{MIN}}(I,O)
\end{equation}
Let \(\{(I_i,O_i)\}_{i=1}^n\) be a calibration dataset that can be used to identify the conformal threshold and evaluate the nonconformity scores for multiple question/answer pairs as follows \cite{ye2024benchmarking}:
\begin{equation}
\alpha_i = \alpha(I_i,O_i)
\quad \text{for } i = 1, \ldots, n
\end{equation}

Define \(q_\alpha\) as the \(\lceil (n+1)(1-\varepsilon)\rceil\)-th quantile of
\(\{\alpha_i\}_{i=1}^n\), which serves as the conformal threshold at an error level \(\varepsilon\) \cite{ye2024benchmarking}:
\begin{equation}
q_\alpha
=
\mathrm{Quantile}_{\lceil (n+1)(1-\varepsilon)\rceil}
\!\left(\{\alpha_i\}_{i=1}^n\right)
\end{equation}

For a new input \(I\), define the prediction set of acceptability as:
\begin{equation}
C(I) = \{\, O : \alpha(I,O) \le q_\alpha \,\}
\end{equation}
and declare any sampled output \(O\) \emph{pass} the test if and only if:
\begin{equation}
\alpha(I,O) \le q_\alpha
\end{equation}
For a new dataset \(\{(I_k,O_k)\}_{k=1}^L\), define the conformal prediction \textit{CP} as:
\begin{equation}
CP=\frac{\sum_{k=1}^L \mathbb{I}(O_k \in C(I_k))}{L}\times 100 \% 
\end{equation}
where $\mathbb{I}$ is an indicator function that yields 1 when the condition is satisfied and 0 otherwise.

\section{Performance Evaluation}
\label{sec:evaluation}

We conduct a comprehensive evaluation of NetTune by analyzing its performance across training on various datasets and data pre-processing methods. In addition, we directly compare NetTune with state-of-the-art LLMs to show its advantages in network configuration applications. 
Our evaluation explores each phase of the experimental workflow illustrated in Figure \ref{fig:blockDiagram}, addressing the encountered challenges and the proposed solutions. 

\subsection{Experiment 1: Performance Impact of the Basic Training Dataset}
\label{sec:Training-dataset}

\begin{figure*}[!t]
  \centering
  \subfloat[IP]{\label{fig:ipcat}\includegraphics[width=0.25\linewidth, trim=25pt 10pt 15pt 0pt, clip]{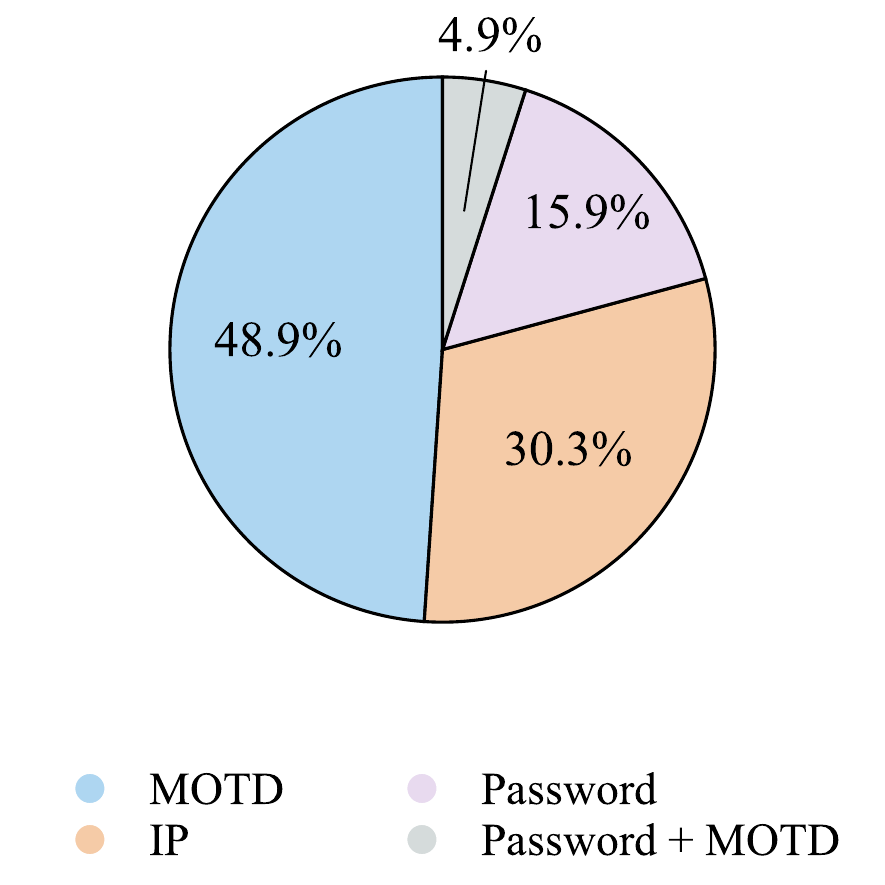}}
  \hfil
  \subfloat[ACL]{\label{fig:aclcat}\includegraphics[width=0.25\linewidth, trim=25pt 10pt 15pt 0pt, clip]{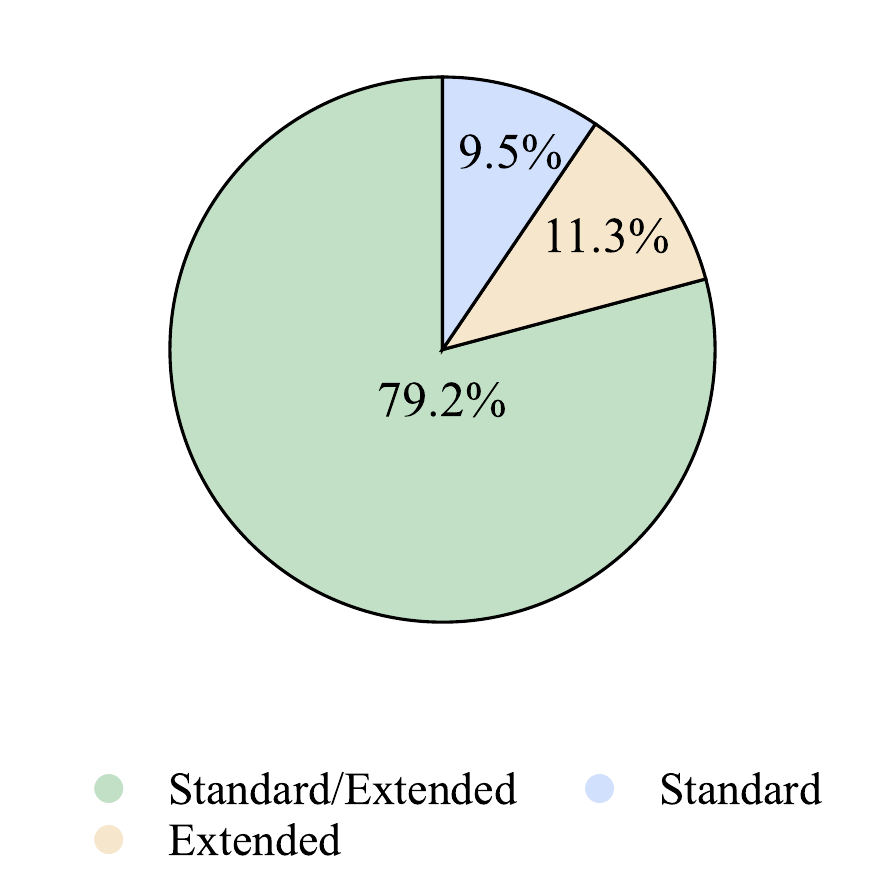}}
  \hfil
  \subfloat[Routing]{\label{fig:routecat}\includegraphics[width=0.25\linewidth, trim=25pt 10pt 15pt 0pt, clip]{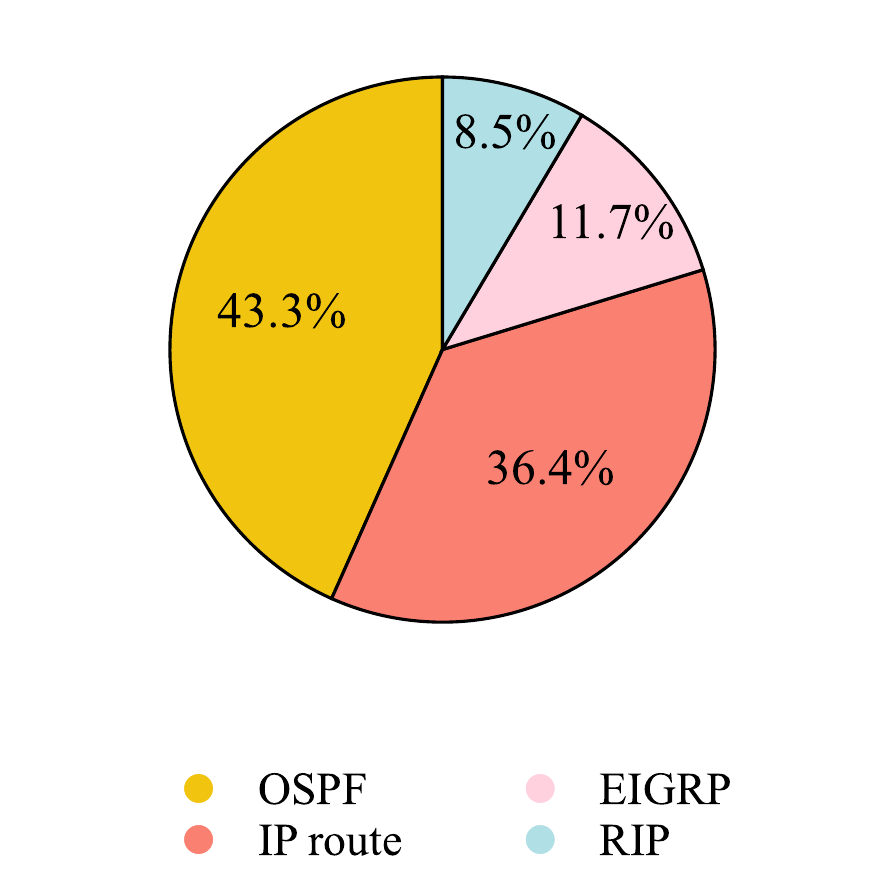}}
  \hfil
  \subfloat[VLAN]{\label{fig:vlancat}\includegraphics[width=0.25\linewidth, trim=25pt 10pt 15pt 0pt, clip]{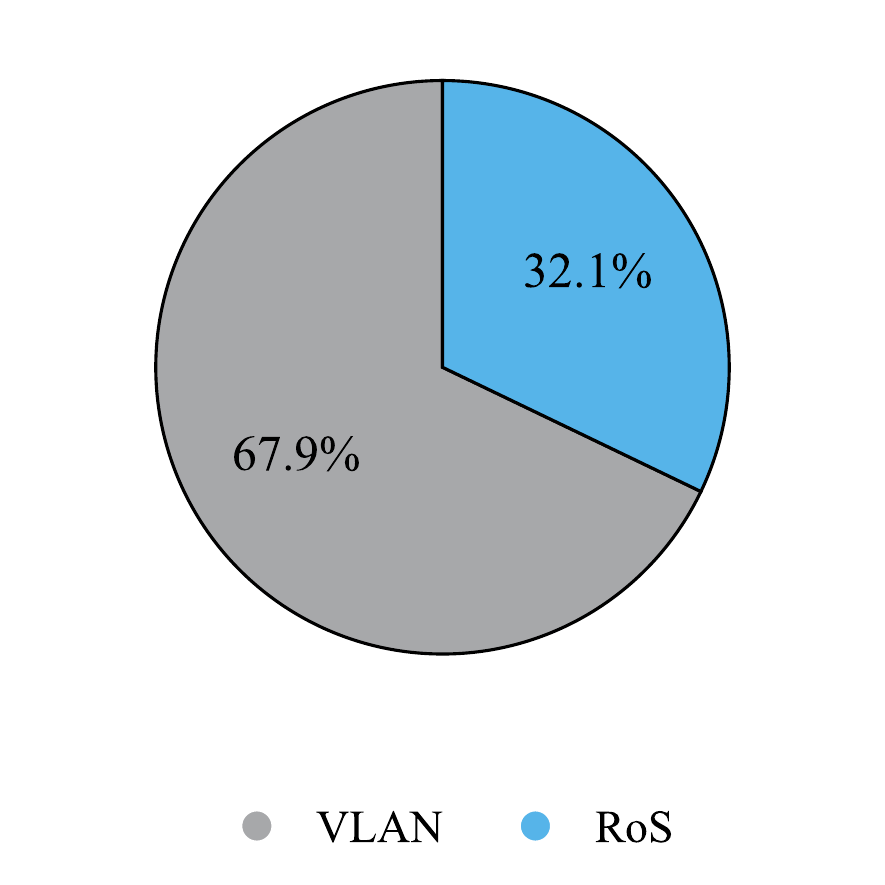}}
  \caption{Categorical distribution of the training dataset.}
  \label{fig:trainingDistribution}
\end{figure*}

We considered two fundamental metrics to evaluate the dataset: quality and quantity. 
This dichotomy distills the key differences that effectively support LLM responses \cite{iyer2024qualityquantitydatascale}. In addition to correctness, the quality feature involves completeness, represented by the wide variety of possible prompts or questions. 
In terms of quantity, increasing the sample size directly enhances adaptability and correctness by exposing the model to more data to support learning and drill down on important concepts. 
Figure \ref{fig:trainingDistribution} shows the data distributions of each subcategory in the training dataset. We constructed a diverse training dataset to ensure comprehensive coverage of CLI operations in routers and switches, with more samples for complex subcategories to further reinforce tasks the LLM may find challenging. 
As shown in the figure, in the IP category, the majority of samples is MOTD. Standard and extended samples are the majority in the ACL category. OSPF, closely followed by RIP, is the majority in the Routing category. Wide scope VLAN samples are the majority in the VLAN category, with the rest on RoS samples.
The testing dataset follows a similar data distribution to ensure a consistent evaluation. 

This evaluation addresses fine tuning with the training dataset (without tagging). We train each model with the LoRA and SFT hyperparameters, shown in Table \ref{tab:hyperparameters}. 
We chose a low rank for LoRA to provide sufficient degrees of freedom for the model to learn new commands, while mitigating the risk of overfitting and utilizing a rank-proportional scaling factor to maintain magnitude stability during adapter updates  \cite{hu2021loralowrankadaptationlarge}. We employ low dropout and weight decay to reduce training corpus memorization and improve the intrinsic learning capabilities of the model, while avoiding the introduction of bias to minimize the number of training parameters. We further leverage the auto-regressive nature of CAUSAL\_LM tasks for sequential command generation. 

For the SFT phase, we select a moderate learning rate to provide a sufficient step size for convergence while maintaining the base model knowledge. We utilize gradient accumulation to simulate an effective batch size of 64, which provides stable gradient estimates by leveraging updates over a wider sample distribution. Furthermore we use a consistent weight decay from LoRA to regularize the training process for three epochs.

With the hyperparameters defined, we fine-tune the basic model to minimize a cross-entropy loss function for three epochs with the dataset and identify the relationship between the training and validation loss to analyze the model's training performance. 

This test provides a baseline for fine-tuning using only the training samples.
Although the training and validation datasets provide insight into the construction and technical aspects of the model, the real-time inference performance of the model remains to be investigated, as it requires the introduction of domain-specific queries that a user may ask.

\begin{table}[!t]
\caption{Model training hyperparameters.}
\label{tab:hyperparameters}
\centering
\renewcommand{\arraystretch}{1.1} 
\begin{tabular}{ll}
\toprule
\textbf{Hyperparameter} & \textbf{Value} \\ \midrule
\textbf{LoRA} & \\ \midrule
Rank ($r$)         & 8 \\ 
Scaling factor ($\alpha$) & 16 \\
Dropout            & 0.1 \\
Weight Decay ($\lambda_l$)       & 0.01 \\
Bias                & None \\ 
Task Type          & CAUSAL\_LM \\ \midrule
\textbf{SFT} & \\ \midrule
Learning Rate ($\eta$)            & $2 \times 10^{-4}$ \\
Gradient Accumulation Steps ($k$)   & 32 \\
Batch Size ($B$)                    & 2 \\
Weight Decay ($\lambda_s$)            & 0.01 \\
Epochs ($E$)                        & 3 \\ \bottomrule
\end{tabular}
\end{table}

\begin{figure*}[!t]
  \centering
  \subfloat[Avg. accuracy vs dataset size\label{fig:Categories}]{
    \includegraphics[width=0.33\textwidth]{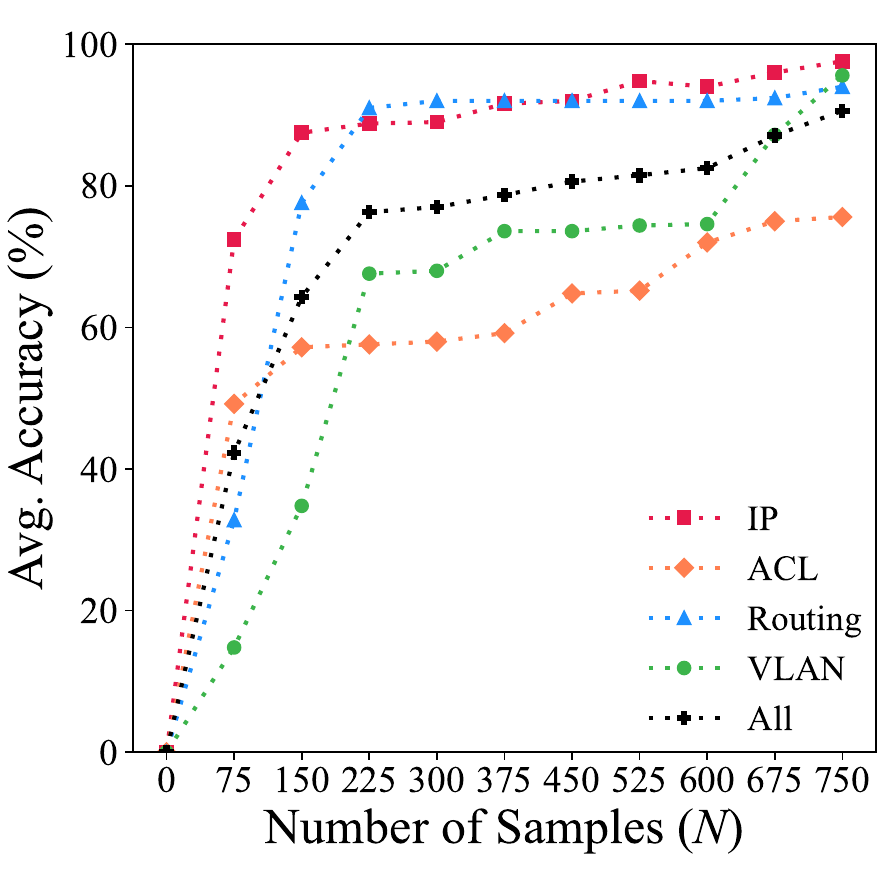}
  }
  \subfloat[Training and validation loss\label{fig:TrainingLoss}]{
    \includegraphics[width=0.33\textwidth]{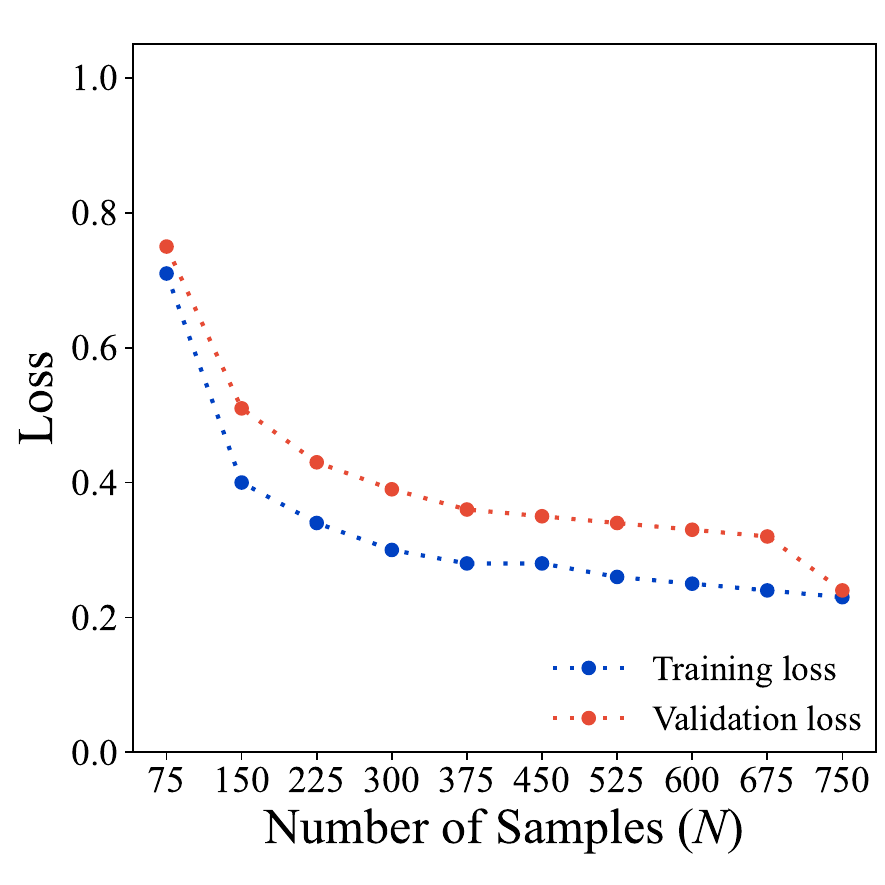}
  }
  \subfloat[Mean token accuracy\label{fig:MeanTokenAccuracy}]{
    \includegraphics[width=0.33\textwidth]{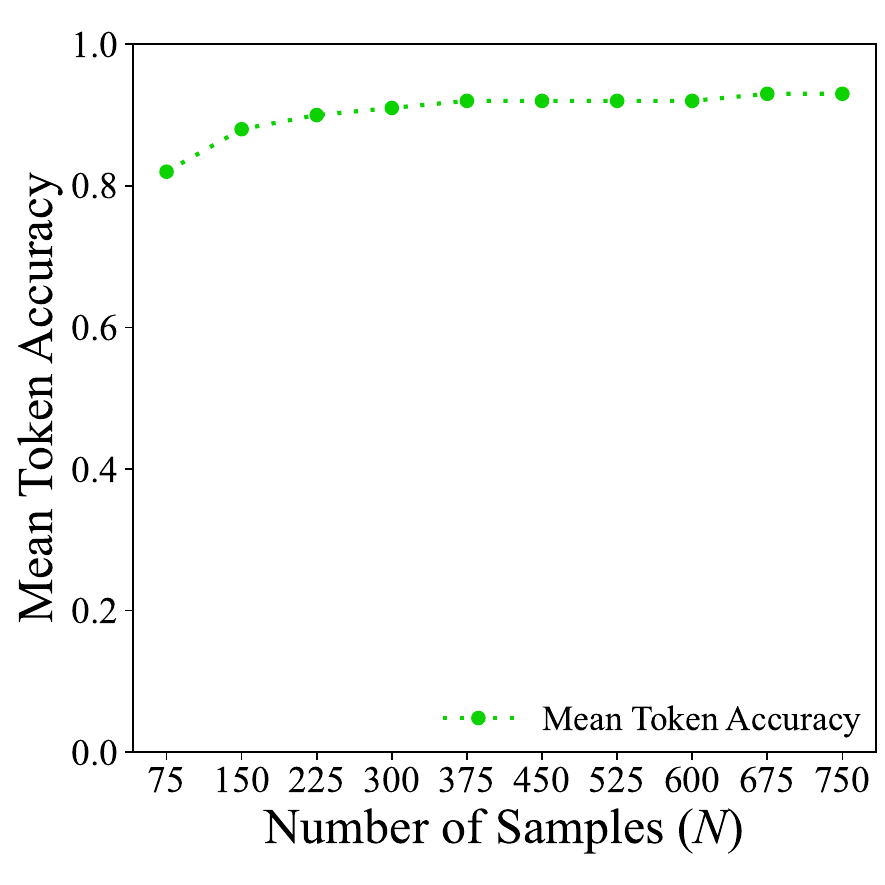}
  }
  \caption{Results of supervised-fine tuning across various dataset sizes.}
  \label{fig:TrainingMetrics}
\end{figure*}

To analyze the impact of the quantity of samples in the training dataset, we leverage the inherent proportionality of the training dataset and reduce its size to generate ten models, each fine-tuned with a portion of the training dataset, from 75 to 750 samples, with a step size of 75 samples.

The results, as shown in Figure \ref{fig:Categories}, indicate that datasets with fewer training samples produce larger variations of results, with training and validation loss intersecting incorrectly or growing very far apart as fine-tuning progresses. Ideally, the training loss should be lower than the validation loss because the model is initially exposed to the training data. We follow the fine-tuning process by observing the convergence of both losses. 

In the analysis of the training and validation losses in Figure \ref{fig:TrainingLoss}, we observe a large improvement in the learning capabilities of the model, as evidenced by a sharp decrease in losses between $N$=75 and $N$=150. This improvement stems from the introduction of new knowledge into the base model. The gap between the training and validation losses diminishes when $N$=750, indicating a stable model with convergence. This indicates that increasing the number of samples beyond this value may yield similar results. 
A similar trend is observed with the mean token accuracy, as shown in Figure \ref{fig:MeanTokenAccuracy}, where a higher token accuracy relates to the model's ability to predict the subsequent token in a sentence. As observed, there is an initial sharp increase, but the curve saturates as $N$ increases, indicating the model's convergence. 

The results in Figure \ref{fig:Categories} show that the models are more successful with both IP and routing prompts but struggle with VLAN and ACL prompts. This issue stems from the inherent complexity of ACL and VLAN prompts, which have more variants than IP and Routing prompts. Furthermore, the Standard and Extended format of ACL prompts  further complicates the responses of the models. As shown in Figure \ref{fig:AllComparisons}, SFT improves the knowledge of the base model to about 75.6\% for ACL, 95.6\% for VLAN, 94\% for Routing, and 97.6\% for IP, indicating a very significant improvement over the base model. While not shown here, the base model Llama-3.1-8b, achieves 0\% accuracy without fine tuning. These accuracy results are also shown in Table \ref{tab:all-results}.

\subsection{Experiment 2: Improvement by Dataset Tagging} 
\label{tagging}

As shown in the SFT column of Table \ref{tab:all-results}, there is stark contrast between the performance of ACL and the other configuration categories for the LLM using SFT alone. Low accuracy translates to frequent CLI syntax errors that deny the configuration of network equipment. The low accuracy of ACL prompts may indicate a lack of clarity or a lack of variety of scenarios in the training samples. Rather than simply increasing the number of training samples, which could also lead to overfitting, we employ tagging. Due to the standard and extended versions of ACL commands in Cisco OS, we tag each ACL sample of the training dataset according to their category to increase the effectiveness of SFT.
The SFT is performed on the base model but with the tagged dataset, using the same fine-tuning parameters as in Experiment 1, with the only difference being the tagged 750 ACL samples. The test uses the same testing dataset, as in Experiment 1, on the fine-tuned Llama with the tagged dataset and reports the outcomes.

\begin{figure*}[!t]
  \centering
  \subfloat[Categorical comparison of strategies]{\label{fig:AllComparisons}\includegraphics[height=5.5cm, trim=5pt 0pt 3pt 0pt, clip]{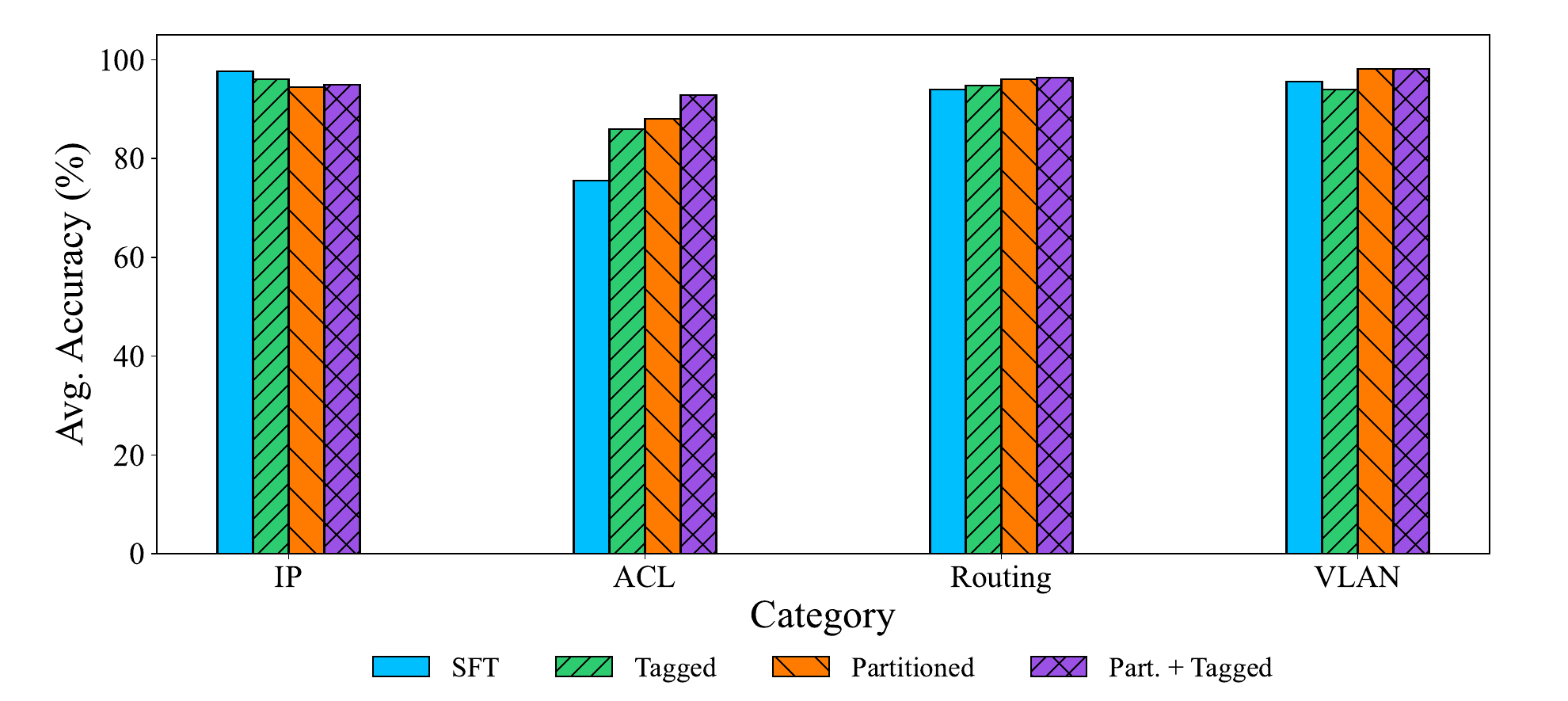}}
  \hspace{0.01\linewidth}
  \subfloat[Overall comparison of strategies]{\label{fig:Strategy}\includegraphics[height=5.5cm, trim=5pt 0pt 20pt 0pt, clip]{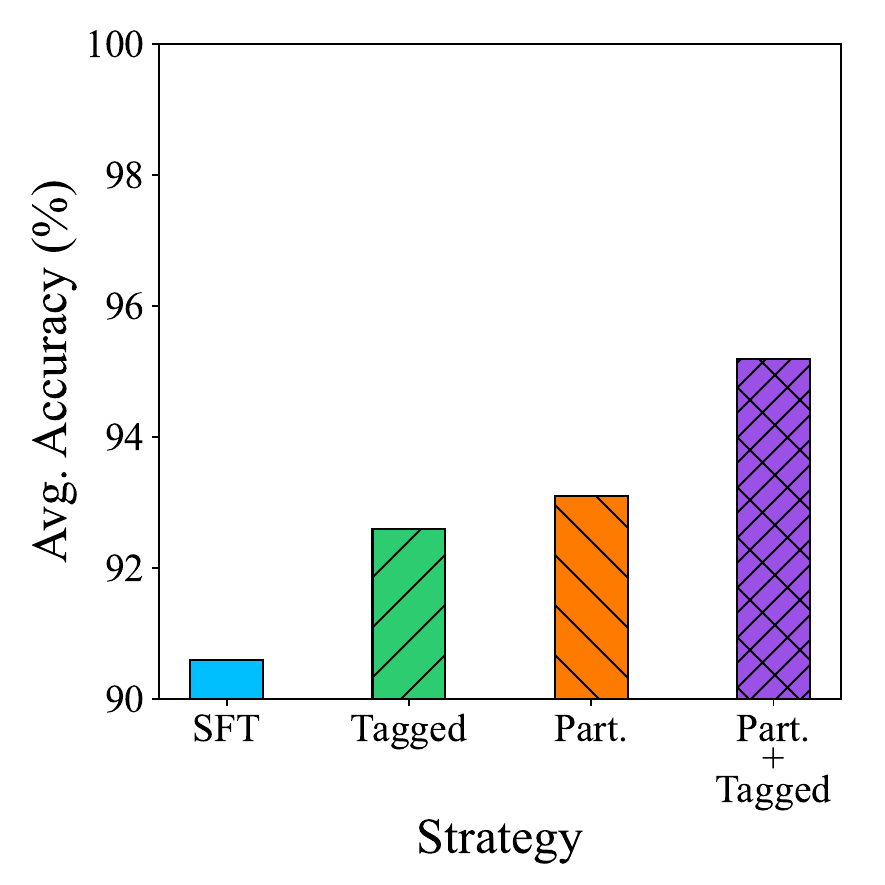}}
  \caption{Comparison of average accuracy with various strategies.}
  \label{fig:comparison}
\end{figure*}

Figure \ref{fig:AllComparisons} shows the average response accuracy with and without tagging to highlight the clear increase in performance resulting from the implementation of the proposed methodology. 
The ACL score increases up to 86\%, and Routing increases up to 94.8\%, while both IP and VLAN decrease to 96\% and 94\%, respectively, from SFT on the original training data (Experiment 1). The slight decrease in these categories stems from the LLMs intrinsic preference to prioritize tagged data over generic data due to the use of special tokens, as they are often converted into unique embedding matrices significantly different from the generic tokens.  
These results show that tagging, as a data pre-processing methodology, greatly improves the performance of a supervised fine-tuned LLM, without negatively altering the performance of SFT, as tagging achieves an average accuracy of 92.6\% across all categories for the entire dataset. 

\subsection{Experiment 3: Performance with Prompt Partitioning}
\label{sec:experiment3}

Due to the variety of the testing dataset and the wide range of networks that are evaluated, it must be noted that not all prompts can be partitioned, especially those that already request the configuration of only one network element. Therefore, 1,664 prompts were obtained by applying the partitioning scheme in Algorithm \ref{alg:partitioning} to the original 1,000 prompts of the testing dataset. 

We evaluate each response generated by NetTune in the GNS3 simulator. As shown in Figure \ref{fig:Strategy}, partitioning increases the average accuracy of ACL up to 88\%, VLAN up to 98.1\%, and Routing up to 96.1\%, but it decreases the accuracy of IP by 3.2\%, down to 94.4\%, all with reference to only SFT. The decrease on accuracy seem to be caused by the expansion of prompts as those that fail, may count more than once.

\subsubsection{Combining All Strategies}

To observe the overall performance of NetTune, we then combine the partitioning scheme with the ACL tag-based tokenization. The resulting 1,664 partitioned test prompts are tested through GNS3, with a focus on the correctness of each individual response. We further perform a direct comparison of each proposed strategy to depict their individual impacts on the overall system. Figure \ref{fig:Strategy} and columns 2 to 5 of Table \ref{tab:all-results} show the accuracy of the fine-tuned model with respect to all proposed strategies and highlight the performance increase with each methodology. 
The combination of tagging and partitioning increases the performance of ACL up to 92.8\%, VLAN up to 98.1\%, Routing up to 96.5\%, while IP decreases by 2.5\%, to 95.1\%, making nevertheless all categories achieve over 95\% accuracy. This achieved performance emphasizes the positive impact such methodologies have on the overall LLM performance.

\subsection{Experiment 4: Performance Comparison with Other Small LLMs}
\label{sec:experiment4}

To assess the impact of base model selection, we perform fine-tuning on several models and measure their effects on the overall performance. To ensure a fair evaluation, we choose models similar to Meta's Llama-3.1-8B in terms of number of parameters and application.

We select StarCoder2-7B \cite{li2023starcodersourceyou} and Mistral-7B-v0.1 \cite{jiang2023mistral7b} because these models are similar to Llama-3.1-8B in the number of parameters and have a similar transformer infrastructure. 

\begin{figure*}[!t]
    \centering
    \subfloat[Comparison of base models\label{fig:baseModel}]{
        \includegraphics[width=0.35\textwidth]{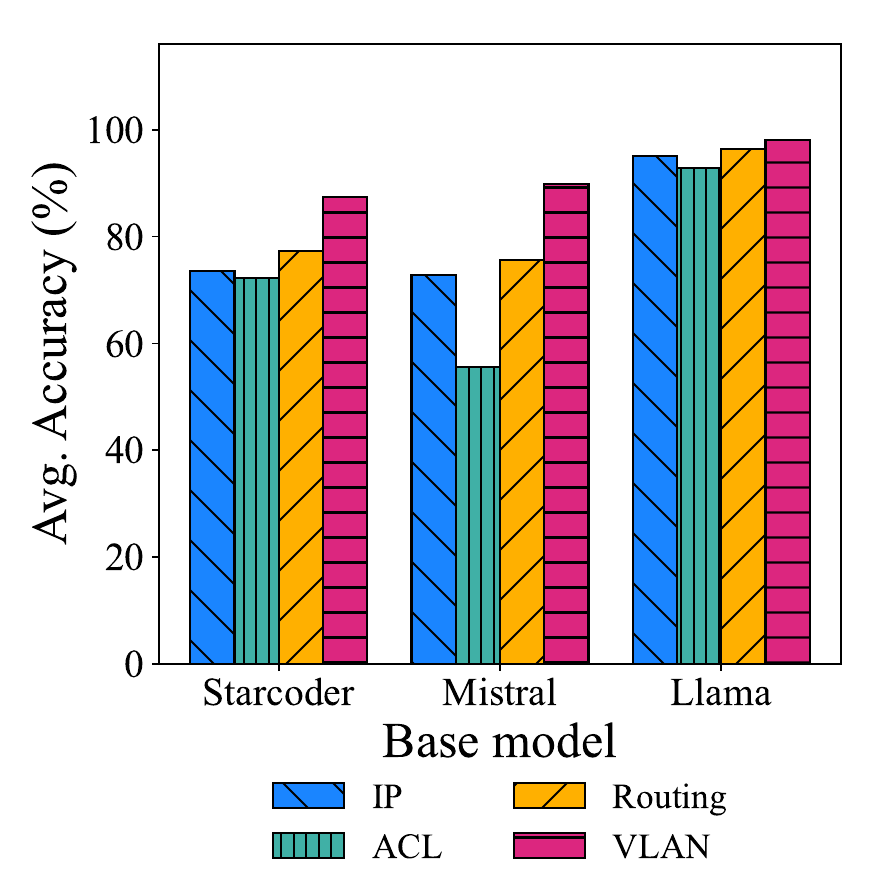}
    }
    \hspace{0.02\textwidth}
    \subfloat[Comparison of state-of-the-art LLMs\label{fig:comparisongralLLM}]{
        \includegraphics[width=0.35\textwidth]{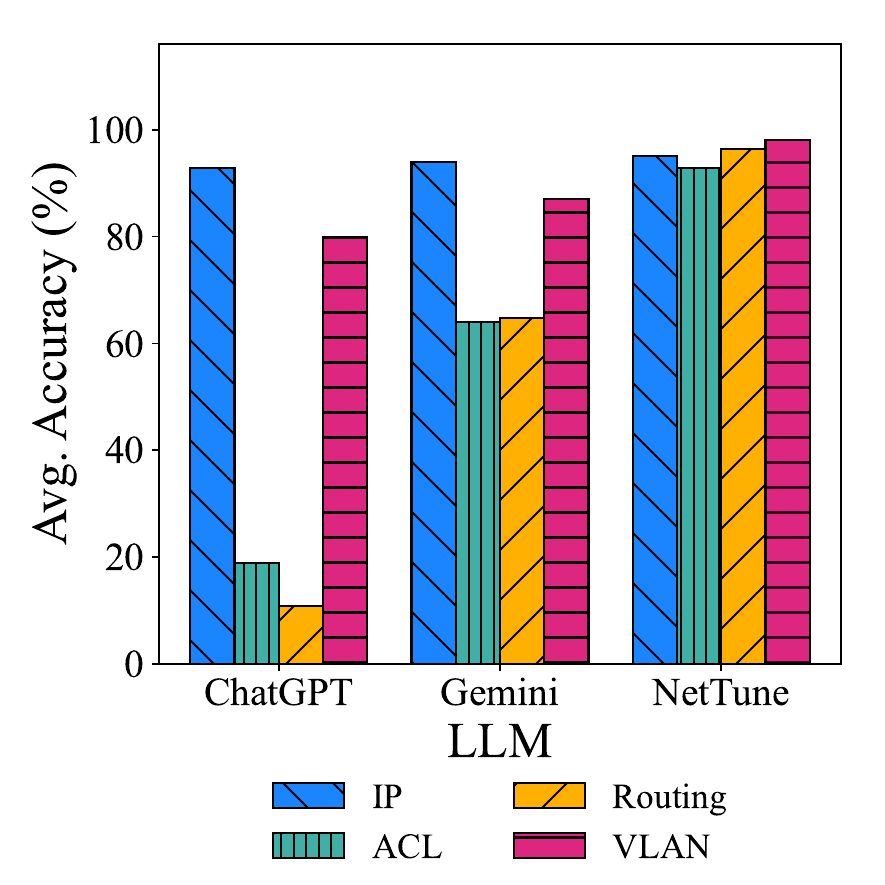}
    }
    \caption{Comparison of NetTune with other models.}
    \label{fig:ComparisonLLM}
\end{figure*}

Figure \ref{fig:baseModel} shows the evaluation results, where Mistral achieves higher accuracy than StarCoder, while Llama outperforms both. The most interesting categories for observation are ACL and Routing, which have higher complexity than IP or VLAN. 

StarCoder struggles with Routing, as it treats each node as independent from the other(s). Such behavior proves to be catastrophic for networking in general. Although being more accurate than StarCoder, Mistral still struggles with longer context prompts and seems to lack categorical generalization capabilities, unlike Llama. Our results indicate the effectiveness of our proposed methodologies on multiple base models, showcasing scalability to multiple base-models. These results also show that Llama achieves the largest improvement among the three from the proposed framework. 

\noindent\textit{NetTune vs. popular high-parameter LLMs:}
To evaluate the impact of fine-tuning, we benchmark NetTune against leading general purpose LLMs, specifically OpenAI's ChatGPT-4o, and Google's Gemini 2.5 Flash. To ensure a rigorous and fair evaluation, we subject all models to the same evaluation methodology and testing dataset as NetTune, and test their responses in GNS3 to evaluate the model's performance.

Figure \ref{fig:comparisongralLLM} shows that NetTune outperforms general-purpose LLMs, with an improvement that depends on the configuration category. For example, NetTune outperforms ChatGPT by 75\% on Routing and Gemini by 28\% on ACL. ChatGPT primarily struggled with prompts for a larger token count and often generated incoherent responses that did not remotely resemble CLI commands. Gemini, on the other hand, was more promising, excelling at simpler prompts, while still struggling with configurations of greater complexity. Overall, NetTune performed the best across all four configuration categories through the combination of fine-tuning processes, instruction tagging, and prompt partitioning. These results suggest that fine-tuning can be successfully utilized for complex domains, such as networking, and can enable the LLM to achieve high accuracy, especially with the proposed approaches. 

\begin{table*}[!t]
\centering
\caption{Comparison of strategies and other models.}
\label{tab:all-results}
\footnotesize
\setlength{\tabcolsep}{6.9pt}
\begin{tabular}{lcccccccc} 
\toprule
\textbf{Category} & \textbf{SFT (\%)} & \textbf{Tagged (\%)} & \textbf{Part. (\%)} & \textbf{Part. + Tagged (\%)} & \textbf{StarCoder (\%)} & \textbf{Mistral (\%)} & \textbf{ChatGPT (\%)} & \textbf{Gemini (\%)} \\
\midrule
IP           & 97.6 & 96.0 & 94.4 & 95.1 & 73.6 & 72.8 & 92.8 & 94.0 \\
ACL          & 75.6 & 86.0 & 88.0 & 92.8 & 72.2 & 55.5 & 18.8 & 64.0 \\
Routing      & 94.0 & 94.8 & 96.1 & 96.5 & 77.3 & 75.7 & 10.8 & 64.8 \\
VLAN         & 95.6 & 94.0 & 98.1 & 98.1 & 87.5 & 89.9 & 80.0 & 87.0 \\
\midrule
\end{tabular}
\end{table*}

\subsection{Analytical Evaluation of NetTune Responses}

We evaluate the overall performance of NetTune with the Bayesian framework and compare it with our test results, and also apply the Conformal Prediction framework to estimate the performance of generated responses using the tokens used in the responses. 
Table \ref{tab:theoreticalComparison} shows that the estimations obtained with the Bayesian framework (BP) and the Conformal Probability (CP) are highly aligned with the test results. The largest difference is observed with BP, with 5\% lower accuracy for VLAN that the test result. This difference shows that there are more output possibility tokens and NetTune has been outputting more accurate outcomes during the test. 

Specifically, the Conformal Prediction at $\epsilon = 0.05$ provides a robust risk assessment that relies solely on the min-logit probabilities generated by NetTune. The observable gaps between the experimental accuracy and the conformal formulation demonstrate the ability of our framework to provide a safety margin, especially in high-variance scenarios, ensuring reliability even under less than ideal conditions.

\begin{table}[!t]
\centering
\caption{Comparison of experimental and theoretical avg. accuracy.}
\label{tab:theoreticalComparison}
\footnotesize
\setlength{\tabcolsep}{3.8pt}
\begin{tabular}{lcccc}
\toprule
\textbf{Category} & \textbf{Exp. (\%)} & \textbf{\textit{BP} (\%)} &
\textbf{\parbox{1.7cm}{\centering \boldmath{$q_\alpha$} \\ $\epsilon=0.05$}} & \textbf{\textit{CP} (\%)} \\
\midrule
IP           & 95.1 & 94.4 & 0.7 & 95.1 \\
ACL          & 92.8 & 92.5 & 0.8 & 92.2 \\
Routing       & 96.5 & 95.7 & 0.7 & 95.3 \\
VLAN      & 98.1 & 97.7 & 0.7 & 93.1 \\
\midrule
\end{tabular}
\end{table}

\section{Conclusions}
\label{sec:conclusions}

In this paper, we propose NetTune, a fine-tuning framework that incorporates sample tagging and prompt partitioning to develop an LLM for effective network configuration. We constructed a database consisting of 3,000 training samples, 600 verification samples, and 1,000 testing prompts based on Cisco IOS configuration commands for Cisco network equipment, providing a practical application of LLM-based network configuration. The LLM generates scripts consisting of sequences of configuration commands that can be executed on network equipment when generated without errors. Correctly generated responses therefore provide the potential for automated network configuration and deployment.
By evaluating multiple training datasets, incorporating sample tagging during fine-tuning, and applying prompt partitioning during inference, we showed that dataset diversity and sample tagging can improve fine-tuning performance. Furthermore, the proposed tagging approach for ACL configurations helps reduce ambiguity associated with the configuration methodology specified by the manufacturer. The improvements obtained through automated prompt partitioning simplify the inference process and improve response quality. Compared with general-purpose models such as ChatGPT and Gemini, NetTune achieves the highest configuration accuracy among the evaluated models. In addition to the empirical evaluation, we analyze accuracy prediction using Bayesian classification and conformal prediction and find that the predicted performance is consistent with the experimental results. These approaches therefore provide a means of estimating LLM performance before conducting exhaustive configuration testing. Overall, NetTune achieves up to 92\% accuracy for ACL, 98\% for VLAN, and 95\% for both IP and routing configuration tasks. These results indicate the potential of NetTune to reduce the need for user intervention in practical network configuration applications.

\bibliographystyle{IEEEtran}
\bibliography{newReferences}
\end{document}